\documentclass[11pt]{article}
\usepackage[margin=1.1in]{geometry}
\usepackage{amsmath,amssymb,amsthm}
\usepackage{booktabs}
\usepackage{hyperref}
\usepackage{enumitem}

\newtheorem{theorem}{Theorem}[section]
\newtheorem{lemma}[theorem]{Lemma}

\newtheorem{corollary}[theorem]{Corollary}

\theoremstyle{definition}
\newtheorem{definition}[theorem]{Definition}
\newtheorem{remark}[theorem]{Remark}

\newcommand{\cost}{\mathrm{cost}}
\newcommand{\Rstar}{R^{*}}
\newcommand{\rstar}{r^{*}}
\newcommand{\fgeo}{f_{\mathrm{geo}}}
\newcommand{\onebit}{\textup{\textsc{1BitCow}}}
\newcommand{\kbit}{\textup{$k$\textsc{BitCow}}}
\newcommand{\smartcow}{\textup{\textsc{SmartCow}}}

\title{A Time-randomness Trade-off for Search on a Line}
\author{Danny Krizanc\\ 
Department of Mathematics and Computer Science\\
Wesleyan University, Middletown, CT\\
 dkrizanc@wesleyan.edu}
\date{}

\begin{document}
\maketitle

\begin{abstract}
We study the classical problem of searching for a target at an unknown position on a line (the cow path problem) when the searcher has access to only a limited number of random bits.
Without randomness the optimal competitive ratio is $9$, and with an unlimited supply of random bits it is $\Rstar=1+\rstar\approx4.5911$, where $\rstar\approx3.5911$ is the unique solution of $\ln r=(1+r)/r$, $r>1$.
We show that with a single unbiased random bit the optimal competitive ratio is $4+2\sqrt2\approx6.8284$, and more generally that the optimal competitive ratio of an algorithm that uses $k$ unbiased random bits is exactly
\[
f(k)\;=\;1+\frac{2}{2^k}\,\min_{x>1}\frac{x\,(x^{2^{k-1}}+1)}{x-1}\;=\;\Rstar\bigl(1+2^{-k}\bigr)+O(4^{-k}).
\]
Thus every additional random bit asymptotically halves the distance to the optimal randomized competitive ratio, and $\log_2(\Rstar/\delta)+O(1)$ random bits are necessary and sufficient to achieve a competitive ratio of $\Rstar+\delta$.
The upper bound is achieved by a geometric search that uses its random bits to choose one of $2^k$ equally spaced offsets; the lower bound is proved by a standard argument that reduces the problem to a linear recurrence inequality.
\end{abstract}

\section{Introduction}

The problem of online search on the line (also known as the cow path problem) has a long history in both the Operations Research and Computer Science literatures. In this problem, a target is placed at an unknown position $t$ on the line. A searcher with no knowledge of $t$ is tasked with finding the target by alternately searching to the left and to the
right of the origin in an increasing pattern. The quality of the searcher's algorithm is measured by its competitive ratio, i.e., the worst-case, over all placements of
the target, of the length of the trajectory
the searcher follows to find the target divided by $|t|$ (the distance travelled by an omniscient searcher who knows where the target has been placed).

A classical result of Beck and Newman \cite{BN70} shows that a straightforward doubling strategy whereby the searcher doubles the distance covered
in each direction in rounds yields a competitive ratio of 9. Furthermore, they show that this is optimal, i.e., no deterministic strategy can achieve a competitive ratio better than 9.
Kao, Reif and Tate \cite{KRT96}  consider randomized strategies for the problem. They provide a randomized strategy (called \smartcow) with competitive ratio
equal to $1+\rstar$,
where $\rstar\approx3.5911$ is the unique solution of $\ln r=(1+r)/r$, $r>1$, and show that this is optimal among all randomized strategies. In their algorithm, the searcher
first picks a random direction to start its search. It then picks a value $\epsilon$ uniformly at random from $[0,1)$ and performs a geometrically expanding
search starting with distance $(\rstar)^\epsilon$, expanding its search by a factor of $\rstar$ in each round.

Observe that the algorithm \smartcow\ must have access to an unbounded number of unbiased random bits in order to choose $\epsilon$. Our interest here is to see what
happens to the competitive ratio if we only have access to a limited number of random bits. For example, what if we are only able to flip a
single unbiased coin in our algorithm? It is not hard to show that using the coin to decide the original direction and then using the doubling strategy of
Beck and Newman results in a competitive ratio of 7 which is better than 9 but worse than $1+\rstar \approx 4.5911$. Can we do better?

Our first result answers this question in the affirmative. We provide an algorithm that uses a single random bit and has a competitive ratio of $4+2\sqrt2\approx6.8284$.
Further we show that this is tight, i.e., any randomized algorithm that uses a single unbiased random bit has competitive ratio at least $4+2\sqrt2$.
We then generalize this result as follows.
Let $f(k)$ denote the optimal competitive ratio for algorithms using $k$ bits, so that $f(0)=9$ (Beck and Newman),  $f(1)=4+2\sqrt2\approx6.8284$, and $\lim_{k\to\infty}f(k)= \Rstar = 1+\rstar\approx 4.5911$ (Kao, Reif and Tate).
We give, for every $k>0$, an explicit $k$-bit algorithm (a geometric sweep with one of $2^k$ equally spaced random offsets) whose competitive ratio is
\[
\fgeo(k)\;=\;1+\frac{2}{2^k}\,\min_{x>1}\frac{x\,(x^{2^{k-1}}+1)}{x-1}
 \;=\;\Rstar\bigl(1+2^{-k}\bigr)+O(4^{-k}).
\]
Furthermore we prove a matching lower bound: every algorithm that uses $k$ unbiased random bits has competitive ratio at least $\fgeo(k)$. Hence
\[
f(k)\;=\;\fgeo(k)\qquad\text{for every }k\ge1
\]
(the formula also gives the classical value $9$ for $k=0$),
so the excess over the Kao--Reif--Tate bound is $\Rstar\,2^{-k}+O(4^{-k})$, i.e., every additional random bit asymptotically halves it, and $\log_2(\Rstar/\delta)+O(1)$ random bits are necessary and sufficient to get within $\delta$ of $\Rstar$.
The first few values are $f(2)\approx5.7218$, $f(3)\approx5.1603$ and $f(4)\approx4.8768$ (see Table~\ref{tab:values}).

\subsection{Related work}

\paragraph{Linear search.}
The linear search problem was introduced by Bellman \cite{Bel63} and Beck \cite{Beck64}; the book of Alpern and Gal \cite{AG03} is a comprehensive source for this and related search games (see also \cite{Gal80}).
The optimal deterministic competitive ratio of $9$ is due to Beck and Newman \cite{BN70}; it was rediscovered by Baeza-Yates, Culberson and Rawlins \cite{BYCR93}, who also treat the generalization in which the target lies on one of $m$ rays emanating from the origin.
The optimal randomized strategy of Kao, Reif and Tate \cite{KRT96} was shown to be optimal for any number of rays by Kao, Ma, Sipser and Yin \cite{KMSY} (see also Schuierer \cite{Schuierer03} and the survey of Tate \cite{Tate16}); as remarked in \cite{KRT96}, closely related results on randomized (mixed) search strategies appear in the search-games literature \cite{Gal80,AG03}.
As noted in \cite{KRT96}, the same two constants, $9$ and $1+\rstar$, appear as the competitive ratios of the deterministic and randomized algorithms of Chrobak and Larmore \cite{CL91} for a problem on metrical service systems.

Many variants of the problem have been studied.
Demaine, Fekete and Gal \cite{DFG06} consider linear search when each change of direction incurs a fixed turn cost, and Bose and De Carufel \cite{BD14} give a general framework in which moving away from and towards the origin are charged by different linear cost functions, which encompasses turn costs and several other models.
Closest in spirit to the present paper are three lines of work in which a second resource is traded for the competitive ratio.
In the first, Czyzowicz et al.\ \cite{CKKNO16} introduced search on a line by $n$ robots moving in parallel, $f$ of which are faulty (they do not detect the target); the cost is the time at which the first reliable robot reaches the target, i.e., in the worst case the time at which the target has been visited by $f+1$ distinct robots.
They gave algorithms (``proportional schedules'') in which the robots follow geometric trajectories with staggered offsets, and Kupavskii and Welzl \cite{KW18} proved that these are optimal.
A randomized strategy that uses $k$ random bits can be viewed in the same collective framework: it is a team of $2^k$ searchers, each following its own deterministic trajectory, whose cost is the \emph{average} of the times at which the team members reach the target (rather than the time at which the first, or the $(f+1)$-st, of them does).
Our optimal algorithm has the same flavour as the proportional schedules of \cite{CKKNO16}, but the trade-off is of a different nature: the optimal ratio for faulty robots depends
on the fraction $(f+1)/n$, whereas the optimal ratio with $k$ random bits depends on the number $2^k$ of trajectories itself.
In the second line of work, Angelopoulos \cite{Ang23} studies linear search when the (deterministic) searcher is given a hint about the target, such as its position, its direction, or an arbitrary $k$-bit string, which may or may not be trustworthy, and analyzes the trade-off between the competitive ratio achieved when the hint is correct and when it is adversarial.
In both that model and ours a number $k$ of bits is the resource of interest; there the bits carry information about the target, whereas here they are independent of the target and serve to hide the searcher's trajectory from the adversary.
Finally, a trade-off between time and a different resource (the number of pebbles available to a finite-state agent) was recently studied for the cow path problem by Dobrev et al.\ \cite{DKKPR26}.

\paragraph{Time--randomness trade-offs.}
Treating randomness as a resource, and quantifying how the performance of an algorithm depends on the number of random bits it uses, goes back at least to the work on oblivious routing by Krizanc, Peleg and Upfal \cite{KPU88,PU89} and on parallel selection \cite{Krizanc96}, where tight trade-offs are established between the number of random bits used and the running time, bridging the gap between the deterministic and randomized complexities of these problems.
The trade-offs in \cite{Krizanc96} are obtained from a general principle that allows one to trade randomness for processors.
More recent examples include the trade-off between the number of random bits and the running time of symmetry breaking in anonymous networks by Seidel, Uitto and Wattenhofer \cite{SUW15}, and separations between randomized and deterministic time--space trade-offs \cite{YZ24}.
The present paper gives a trade-off of this kind for an online search problem, where the role of time is played by the competitive ratio.
In contrast with the earlier results, which are asymptotic, here the optimal performance is determined exactly for every number of random bits.

\paragraph{Barely random online algorithms.}
Online algorithms that use a number of random bits that is independent of the length of the input were called \emph{barely random} by Reingold, Westbrook and Sleator \cite{RWS94}, and have been designed for many problems, e.g., list update \cite{RWS94} and multiprocessor scheduling \cite{Seiden03}.
For some scheduling problems the power of a single random bit has been determined or bounded from both sides: Chrobak et al.\ \cite{CJST07} give an algorithm for scheduling equal-length jobs that uses one random bit and beats every deterministic algorithm, and Fung, Poon and Zheng \cite{FPZ14} give a $2$-competitive algorithm for scheduling equal-length intervals that chooses between two deterministic algorithms, together with a matching lower bound of $2$ for all algorithms of this type.
Our bound for one random bit is a result of the same kind for linear search.
The relationship between the number of random bits and the number of bits of advice needed to achieve a given competitive ratio is studied in \cite{KK11,BHKKR12}.
Recently, Cosson and Massouli\'e \cite{CM24} showed that for metrical task systems on $n$ points any randomized algorithm can be simulated using only $2\log n$ random bits at the cost of a factor of two in the competitive ratio, and Borodin, Karavasilis and Zhang \cite{BKZ25} showed how barely random algorithms can be simulated deterministically when the input arrives in random order.
These general results do not apply to linear search (which is not a metrical task system on a finite metric space, and has no input sequence whose order could be exploited), and even where they apply they lose constant factors.
We are not aware of previous work that determines the optimal competitive ratio of an online problem exactly as a function of the number of random bits available.

\subsection{Outline of the paper}

Section~\ref{sec:prelim} contains the definitions of deterministic and randomized search strategies and of the competitive ratio, explains why an algorithm that uses $k$ random bits is a uniform mixture of $2^k$ deterministic strategies, and introduces geometric strategies.
In Section~\ref{sec:onebit} we present the algorithm \onebit, which uses a single random bit and has competitive ratio $4+2\sqrt2$, and prove that no algorithm that uses a single random bit can do better.
Section~\ref{sec:kbits} generalizes both the algorithm and the lower bound to $k$ random bits, and derives the asymptotic behaviour of the resulting trade-off.
We conclude in Section~\ref{sec:conclusions} with some open problems.

\section{Preliminaries}\label{sec:prelim}

\subsection{Deterministic search strategies}

A searcher is initially located at the origin of the real line and a target is located at an unknown point $t$.
The distance of the target from the origin is $|t| \geq 1$, and we say that the target is to the \emph{right} of the origin if $t>0$ and to the \emph{left} if $t<0$.
The searcher moves along the line and finds the target when it first reaches the point $t$; the cost of the search is the total distance travelled by the searcher up to that moment.

A \emph{deterministic search strategy} is a pair $S=(D;\,x_0,x_1,x_2,\dots)$ consisting of an \emph{initial direction} $D\in\{\text{right}, \text{left} \}$  
and an infinite sequence of positive reals, the \emph{turn points}.
The strategy proceeds in rounds $i=0,1,2,\dots$: in round $i$ the searcher starts at the origin, moves a distance $x_i$, turns, and moves back to the origin.
The rounds alternate between the two sides of the origin, round $0$ being in the initial direction $D$.
We call $x_i$ a \emph{right turn point} of $S$ if in round $i$ the searcher moves to the right and a \emph{left turn point} otherwise.
It is well known (see, e.g., \cite{BYCR93,Gal80}) that there is no loss of generality in restricting attention to strategies of this form: any trajectory of the searcher can be replaced by one of this form without increasing the cost of finding any target.
Moreover, a round that does not go beyond the previous round on the same side can be deleted (and the two neighbouring rounds, which are on the same side, merged into one) without increasing the cost of finding any target; since no target is found in such a round, repeating this for all such rounds yields a strategy whose cost is at most that of the original one for every target.
Hence we may, and shall, assume that
\begin{equation}\label{eq:increasing}
x_{i+2}>x_i\qquad\text{for all }i\ge0 ,
\end{equation}
that is, the right turn points of $S$ are increasing in the order in which they are visited, and so are the left turn points.
We also assume that the right turn points as well as the left turn points of $S$ are unbounded, since otherwise some targets are never found.
Note that we do \emph{not} assume that $x_{i+1}\ge x_i$.

A target at point $t$ is found by $S$ in the first round that is on the same side as $t$ and whose turn point is at distance at least $|t|$.
If this is round $i$, then the searcher has completed rounds $0,\dots,i-1$, and therefore
\begin{equation}\label{eq:cost}
\cost(S,t)\;=\;2\sum_{j<i}x_j\;+\;|t| .
\end{equation}

\subsection{Strategies that use \textit{k} random bits}

We consider randomized strategies that have access to a source of independent unbiased random bits and that use at most $k$ random bits \emph{in the worst case}, i.e., on every execution.
Until the target is found the searcher receives no information, so its trajectory is a function of the outcomes of the random bits alone.
More precisely, such a strategy is described by a binary tree of depth at most $k$ whose internal nodes correspond to requests for a random bit and whose leaves correspond to deterministic search strategies; a leaf at depth $\ell\le k$ is reached with probability $2^{-\ell}$.
Hence the strategy is a probability distribution over deterministic strategies in which every probability is an integer multiple of $2^{-k}$, or equivalently (repeating the strategy of a leaf at depth $\ell$ exactly $2^{k-\ell}$ times) a uniform distribution over a multiset of $2^k$ deterministic strategies.
Conversely, a uniform distribution over a multiset of $2^k$ deterministic strategies can be sampled with exactly $k$ random bits.

\begin{definition}
Let $k\ge0$ and $m=2^k$. A \emph{$k$-bit strategy} is a multiset $\mathcal S=\{S_1,\dots,S_m\}$ of deterministic search strategies. Its (expected) cost for a target at point $t$ is
\[
\cost(\mathcal S,t)\;=\;\frac1m\sum_{j=1}^m\cost(S_j,t).
\]
\end{definition}

We emphasize that we measure the worst-case number of random bits, as in \cite{Krizanc96,PU89}.
A different measure is the \emph{expected} number of random bits used.
By a classical result of Knuth and Yao \cite{KY76}, sampling from a distribution with probabilities $p_1,p_2,\dots$ requires on average between $H$ and $H+2$ unbiased random bits, where $H=\sum_i p_i\log_2(1/p_i)$ is the entropy of the distribution, whereas a strategy that is chosen with probability $p_i$ forces at least $\log_2(1/p_i)$ random bits to be used in the worst case \cite{Krizanc96}.
In particular, a randomized strategy may use a small expected number of random bits and nevertheless randomize over infinitely many deterministic strategies; the results of this paper do not apply to such strategies (see Section~\ref{sec:conclusions}).

\subsection{Competitive ratio}

\begin{definition}
A $k$-bit strategy $\mathcal S$ is \emph{$R$-competitive} if there is a constant $c$ such that
\[
\cost(\mathcal S,t)\;\le\;R\,|t|+c\qquad\text{for all $t$ with $|t|\ge1$.}
\]
The \emph{competitive ratio} of $\mathcal S$ is the infimum of all $R$ for which $\mathcal S$ is $R$-competitive, and $f(k)$ denotes the infimum of the competitive ratios of all $k$-bit strategies.
\end{definition}

The additive constant $c$ is allowed as in \cite{KRT96}. All our upper bounds hold with $c=0$, and all our lower bounds hold for every value of $c$.
Since a $k$-bit strategy can be turned into a $(k+1)$-bit strategy by repeating each of its members twice, $f$ is non-increasing.
In this notation, the results of \cite{BN70} and \cite{KRT96} state that $f(0)=9$ and that $f(k)\ge\Rstar$ for all $k$, where throughout the paper
\[
\rstar\approx3.5911\ \text{ is the unique solution of }\ \ln r=\frac{1+r}{r},\ r>1,\qquad\text{and}\qquad \Rstar=1+\rstar\approx4.5911 .
\]

\subsection{Geometric strategies}

All the strategies used in our upper bounds are of the following simple form.

\begin{definition}
Let $r>1$, $\varepsilon\ge0$ and $D\in\{\text{right}, \text{left} \}$. The \emph{geometric strategy with ratio $r$, offset $\varepsilon$ and initial direction $D$} is the deterministic strategy with initial direction $D$ and turn points $x_i=r^{\,i+\varepsilon}$, $i=0,1,2,\dots$
\end{definition}

For example, the doubling strategy is the geometric strategy with ratio $2$, offset $0$ and initial direction right, and the algorithm \smartcow\ of \cite{KRT96} chooses an initial direction uniformly at random and an offset $\varepsilon$ uniformly at random from $[0,1)$, and then follows the geometric strategy with ratio $\rstar$, offset $\varepsilon$ and the chosen initial direction.

\section{One random bit}\label{sec:onebit}

\subsection{The algorithm}

The algorithm \onebit\ is shown in Figure~\ref{fig:onebit}. It uses its random bit to choose the initial direction, and then follows a geometric strategy whose ratio $1+\sqrt2\approx2.4142$ lies between the ratio $2$ of the optimal deterministic strategy and the ratio $\rstar\approx3.5911$ of \smartcow.

\begin{figure}[ht]
\centering
\fbox{\begin{minipage}{0.86\textwidth}
\textbf{Algorithm} \onebit
\begin{enumerate}[label=\arabic*.,leftmargin=2em,itemsep=1pt,topsep=3pt]
\item $r\leftarrow1+\sqrt2$.
\item Use the random bit to choose $D$ uniformly at random from $\{\text{right},\text{left}\}$.
\item \textbf{for} $i=0,1,2,\dots$ \textbf{do}
 \begin{enumerate}[label=,leftmargin=1.5em,itemsep=0pt,topsep=0pt]
 \item starting at the origin, move distance $r^{\,i}$ in direction $D$ if $i$ is even and in the direction opposite to $D$ if $i$ is odd, and return to the origin;
 \item stop as soon as the target is found.
 \end{enumerate}
\end{enumerate}
\end{minipage}}
\caption{The algorithm \onebit.}\label{fig:onebit}
\end{figure}

\begin{theorem}\label{thm:onebit-upper}
For every target $t$ with $|t|\ge1$, the expected cost of \onebit\ is less than $(4+2\sqrt2)\,|t|$. Hence \onebit\ has competitive ratio at most $4+2\sqrt2$.
\end{theorem}
\begin{proof}
We analyse the algorithm for an arbitrary ratio $r>1$. 
The algorithm is the $1$-bit strategy $\{S_{+},S_{-}\}$, where $S_{+}$ and $S_{-}$ are the geometric strategies with ratio $r$, offset $0$ and initial directions right and left, respectively.
Let $t$ be a target with $|t|\ge1$, and let $j\ge0$ be the smallest integer with $r^{\,j}\ge|t|$, so that $r^{\,j-1}<|t|$ if $j\ge1$.
In exactly one of the two strategies round $j$ is on the side of $t$.
That strategy does not find the target before round $j$, since its earlier rounds on the side of $t$ have turn points at most $r^{\,j-2}<|t|$, and it finds the target in round $j$; by \eqref{eq:cost} its cost is $2\sum_{i<j}r^{\,i}+|t|<2r^{\,j}/(r-1)+|t|$.
In the other strategy rounds $j-1$ and $j+1$ are on the side of $t$; as $r^{\,j-1}<|t|\le r^{\,j+1}$, it finds the target in round $j+1$ at cost $2\sum_{i\le j}r^{\,i}+|t|<2r^{\,j+1}/(r-1)+|t|$.
Therefore the expected cost is less than
\[
|t|+\frac{r^{\,j}+r^{\,j+1}}{r-1}\;<\;\Bigl(1+\frac{r\,(r+1)}{r-1}\Bigr)\,|t| ,
\]
where we used $r^{\,j}<r\,|t|$ (if $j=0$ this holds because $r^0=1\le|t|$).
The function $r(r+1)/(r-1)$ is minimized over $r>1$ at $r=1+\sqrt2$, where its value is $3+2\sqrt2$.
\end{proof}

The analysis is tight: for a target just beyond a turn point $r^{\,j-1}$ the expected cost approaches $(1+r(r+1)/(r-1))\,|t|$ as $j$ grows.
For $r=2$ the bound is $7|t|$, the competitive ratio of the doubling strategy with a random initial direction mentioned in the introduction.

\subsection{The lower bound}

\begin{theorem}\label{thm:onebit-lower}
Every randomized search strategy that uses a single unbiased random bit has competitive ratio at least $4+2\sqrt2$.
\end{theorem}

The proof is based on two lemmas. Since they will be used again in Section~\ref{sec:kbits}, we state them for an arbitrary number of strategies.
Let $S_1,\dots,S_m$ be deterministic search strategies. We denote by
\[
a_1\le a_2\le a_3\le\cdots\qquad\text{and}\qquad b_1\le b_2\le b_3\le\cdots
\]
the right turn points and the left turn points, respectively, of \emph{all} the strategies $S_1,\dots,S_m$ together, listed in non-decreasing order (a value that is a turn point of several strategies is listed once for each of them).
Both lists are infinite and unbounded. We write
\[
A_n=a_1+\dots+a_n,\qquad B_n=b_1+\dots+b_n,\qquad A_0=B_0=0,
\]
and we let $p\in\{0,\dots,m\}$ be the number of strategies among $S_1,\dots,S_m$ whose initial direction is left.

\begin{lemma}\label{lem:exchange}
Let $n\ge1$.
\begin{enumerate}[label=(\alph*),leftmargin=2em]
\item If $a_n<a_{n+1}$, then for every target $t>0$ with $a_n<t<a_{n+1}$,
\[
\sum_{j=1}^m\cost(S_j,t)\;\ge\;2\bigl(A_n+B_{n+p}\bigr)+m\,t .
\]
\item If $b_n<b_{n+1}$, then for every target $t<0$ with $b_n<|t|<b_{n+1}$,
\[
\sum_{j=1}^m\cost(S_j,t)\;\ge\;2\bigl(B_n+A_{n+m-p}\bigr)+m\,|t| .
\]
\end{enumerate}
\end{lemma}
\begin{proof}
(a) For each $j$ let $q_j$ be the number of right turn points of $S_j$ that are at most $a_n$. Since $a_n<a_{n+1}$, the right turn points counted in this way are exactly $a_1,\dots,a_n$; in particular $q_1+\dots+q_m=n$.
By \eqref{eq:increasing} the right turn points of $S_j$ are increasing in the order in which they are visited. Hence the $q_j$ right turn points of $S_j$ that are at most $a_n$ belong to its first $q_j$ rounds to the right, and $S_j$ finds the target $t$ in its $(q_j+1)$-st round to the right, whose turn point is at least $a_{n+1}>t$.
Before that round, $S_j$ completes its first $q_j$ rounds to the right and, since the rounds alternate, its first $q_j+e_j$ rounds to the left, where $e_j=1$ if the initial direction of $S_j$ is left and $e_j=0$ otherwise.
By \eqref{eq:cost}, $\cost(S_j,t)-t$ is twice the sum of the turn points of these rounds.
Summing over $j$, the turn points of the rounds to the right contribute exactly $a_1+\dots+a_n=A_n$.
The rounds to the left are $\sum_j(q_j+e_j)=n+p$ in number, and their turn points are $n+p$ different entries of the list $b_1\le b_2\le\cdots$; hence their sum is at least the sum $B_{n+p}$ of the $n+p$ smallest entries.

(b) follows by exchanging the roles of left and right; the number of strategies whose initial direction is right is $m-p$.
\end{proof}

In words: for a target just beyond the $n$-th smallest right turn point, the searchers must together have travelled to all of the $n$ smallest right turn points, and to at least $n+p$ different left turn points.

The second lemma is a statement about linear recurrence inequalities.
Statements of this type are standard in the analysis of search problems: the classical lower bound of $9$ is obtained from a recurrence of this kind, and the lemma can also be derived from the general theorem of Gal on minimax search trajectories \cite{Gal80,AG03} (see also the related technique of Schuierer \cite{Schuierer01}), which reduces such problems to geometric sequences.
For completeness we include a short direct proof. For a real number $h>0$ let
\begin{equation}\label{eq:mu}
\mu_h\;=\;\min_{x>1}\frac{x\,(x^h+1)}{x-1}.
\end{equation}
The minimum exists since the function tends to infinity both as $x\to1$ and as $x\to\infty$. For $h=1$ the function is $x(x+1)/(x-1)$, so $\mu_1=3+2\sqrt2$, attained at $x=1+\sqrt2$.

\begin{lemma}\label{lem:recurrence}
Let $h\ge1$ be an integer and let $\gamma>0$ and $c$ be real numbers. Suppose that $(T_n)_{n\ge n_0}$ is a non-decreasing, unbounded sequence of positive reals such that
\begin{equation}\label{eq:recurrence}
T_{n+h}+T_n\;\le\;\gamma\,(T_n-T_{n-1})+c\qquad\text{for all sufficiently large $n$.}
\end{equation}
Then $\gamma\ge\mu_h$.
\end{lemma}
\begin{proof}
Let $\tau_n=T_n/T_{n-1}\ge1$ for $n>n_0$. Dividing \eqref{eq:recurrence} by $T_n$ gives, for all sufficiently large $n$,
\begin{equation}\label{eq:ratio}
\tau_{n+1}\tau_{n+2}\cdots\tau_{n+h}\;=\;\frac{T_{n+h}}{T_n}\;\le\;\gamma-1-\frac{\gamma}{\tau_n}+\frac{c}{T_n}.
\end{equation}
We first show that the sequence $(\tau_n)$ is bounded. Since $(T_n)$ is non-decreasing and $h\ge1$, we have $T_{n+1}\le T_{n+h}$ and hence $\tau_{n+1}\le T_{n+h}/T_n$. Dropping the negative term $-\gamma/\tau_n$ in \eqref{eq:ratio} we get $\tau_{n+1}\le\gamma-1+|c|/T_n$, and since $(T_n)$ is non-decreasing and unbounded, $|c|/T_n\to0$. Thus $1\le\tau_n\le\gamma$ for all sufficiently large $n$, and $L=\liminf_{n\to\infty}\tau_n$ is a real number with $L\ge1$.
Fix $\eta\in(0,1)$. For all sufficiently large $n$ we have $\tau_n\ge L-\eta$, and there are infinitely many $n$ with $\tau_n\le L+\eta$. For such $n$, \eqref{eq:ratio} yields
\[
(L-\eta)^h\;\le\;\gamma-1-\frac{\gamma}{L+\eta}+\frac{c}{T_n}.
\]
Letting first $n\to\infty$ along these indices and then $\eta\to0$, we obtain $L^h\le\gamma-1-\gamma/L$, that is, $\gamma\,(L-1)\ge L\,(L^h+1)$.
As the right-hand side is positive, $L>1$, and therefore $\gamma\ge L(L^h+1)/(L-1)\ge\mu_h$.
\end{proof}

\begin{proof}[Proof of Theorem~\ref{thm:onebit-lower}]
Let $\{S_1,S_2\}$ be a $1$-bit strategy that is $R$-competitive, so that for some constant $c$
\begin{equation}\label{eq:onebit-assumption}
\cost(S_1,t)+\cost(S_2,t)\;\le\;2R\,|t|+2c\qquad\text{for all $t$ with $|t|\ge1$.}
\end{equation}
We use the notation introduced before Lemma~\ref{lem:exchange}, with $m=2$.

Let $n$ be such that $a_n\ge1$, and let $n'\ge n$ be the largest index with $a_{n'}=a_n$ (it exists because the list $a_1\le a_2\le\cdots$ is unbounded). Applying Lemma~\ref{lem:exchange}(a) with $n'$ in place of $n$, and \eqref{eq:onebit-assumption}, to targets $t>a_{n'}$ that tend to $a_{n'}=a_n$, we get $2(A_{n'}+B_{n'+p})+2a_n\le2Ra_n+2c$. Since the sequences $(A_n)$ and $(B_n)$ are non-decreasing, this implies
\begin{equation}\label{eq:right}
A_n+B_{n+p}\;\le\;(R-1)\,a_n+c .
\end{equation}
In the same way, Lemma~\ref{lem:exchange}(b) gives, for all $n$ with $b_n\ge1$,
\begin{equation}\label{eq:left}
B_n+A_{n+2-p}\;\le\;(R-1)\,b_n+c .
\end{equation}
Now define $T_n=A_n+B_{n+p-1}$ for $n\ge1$. Adding \eqref{eq:right} for the index $n$ and \eqref{eq:left} for the index $n+p-1$ we obtain, for all sufficiently large $n$,
\begin{align*}
T_n+T_{n+1}\;&=\;\bigl(A_n+B_{n+p}\bigr)+\bigl(B_{n+p-1}+A_{n+1}\bigr)\\
&\le\;(R-1)\bigl(a_n+b_{n+p-1}\bigr)+2c\;=\;(R-1)\,(T_n-T_{n-1})+2c .
\end{align*}
The sequence $(T_n)$ is positive, non-decreasing and unbounded. By Lemma~\ref{lem:recurrence} with $h=1$ and $\gamma=R-1$, we conclude that $R-1\ge\mu_1=3+2\sqrt2$.
\end{proof}

\begin{corollary}\label{cor:onebit}
$f(1)=4+2\sqrt2$.
\end{corollary}

\section{\textit{k} random bits}\label{sec:kbits}

Throughout this section $k\ge1$, $m=2^k$ and $h=m/2=2^{k-1}$. With $\mu_h$ as in \eqref{eq:mu}, let
\begin{equation}\label{eq:fgeo}
\fgeo(k)\;=\;1+\frac{\mu_h}{h}\;=\;1+\frac{2}{m}\,\min_{x>1}\frac{x\,(x^{m/2}+1)}{x-1}.
\end{equation}
For $k=1$ this is $1+\mu_1=4+2\sqrt2$. (The formula also makes sense for $k=0$, where it gives $1+2\min_{x>1}x(\sqrt x+1)/(x-1)=9$.)

The minimum in \eqref{eq:fgeo} is attained at a unique point $\rho_k>1$. Indeed, the derivative of $x(x^h+1)/(x-1)$ has the same sign as $g(x)=h\,x^{h+1}-(h+1)\,x^h-1$, and $g(1)=-2<0$, $g(x)\to\infty$ as $x\to\infty$, and $g'(x)=h(h+1)x^{h-1}(x-1)>0$ for $x>1$. Thus $\rho_k$ is the unique root of
\begin{equation}\label{eq:rho}
h\,x^{h+1}-(h+1)\,x^h-1=0
\end{equation}
in $(1,\infty)$. We also let $r_k=\rho_k^{\,h}$. For example $\rho_1=r_1=1+\sqrt2$, while $\rho_2\approx1.6777$ is the root of $2x^3-3x^2-1=0$ and $r_2=\rho_2^2\approx2.8145$; further values are given in Table~\ref{tab:values}.

\subsection{The algorithm}

The algorithm \kbit\ is shown in Figure~\ref{fig:kbit}. It is a discrete version of \smartcow: one random bit is used to choose the initial direction and the remaining $k-1$ random bits are used to choose the offset among $2^{k-1}$ equally spaced values in $[0,1)$.
For $k=1$ the offset is always $0$ and the algorithm is \onebit.

\begin{figure}[ht]
\centering
\fbox{\begin{minipage}{0.86\textwidth}
\textbf{Algorithm} \kbit\quad($k\ge1$)
\begin{enumerate}[label=\arabic*.,leftmargin=2em,itemsep=1pt,topsep=3pt]
\item $m\leftarrow2^k$;\quad $r\leftarrow r_k=\rho_k^{\,m/2}$, where $\rho_k>1$ is the root of \eqref{eq:rho}.
\item Use one random bit to choose $D$ uniformly at random from $\{\text{right},\text{left}\}$.
\item Use $k-1$ random bits to choose $j$ uniformly at random from $\{0,1,\dots,\frac m2-1\}$;\quad $\varepsilon\leftarrow 2j/m$.
\item \textbf{for} $i=0,1,2,\dots$ \textbf{do}
 \begin{enumerate}[label=,leftmargin=1.5em,itemsep=0pt,topsep=0pt]
 \item starting at the origin, move distance $r^{\,i+\varepsilon}$ in direction $D$ if $i$ is even and in the direction opposite to $D$ if $i$ is odd, and return to the origin;
 \item stop as soon as the target is found.
 \end{enumerate}
\end{enumerate}
\end{minipage}}
\caption{The algorithm \kbit.}\label{fig:kbit}
\end{figure}

\begin{theorem}\label{thm:kbit-upper}
Let $k\ge1$. For every target $t$ with $|t|\ge1$, the expected cost of \kbit\ is less than $\fgeo(k)\,|t|$. Hence \kbit\ has competitive ratio at most $\fgeo(k)$.
\end{theorem}
\begin{proof}
Write $\rho=\rho_k$ and $r=\rho^{\,h}$. For $D\in\{\text{right},\text{left}\}$ and $0\le j<h$ let $S_{D,j}$ be the geometric strategy with ratio $r$, offset $2j/m=j/h$ and initial direction $D$; the algorithm is the $k$-bit strategy consisting of these $m$ strategies.
The turn point of round $i$ of $S_{D,j}$ is $r^{\,i+j/h}=\rho^{\,hi+j}$. The rounds of $S_{\text{right},j}$ to the right are the rounds with $i$ even, so its right turn points are $\rho^{\,m\ell+j}$, $\ell\ge0$; the rounds of $S_{\text{left},j}$ to the right are the rounds with $i$ odd, so its right turn points are $\rho^{\,m\ell+h+j}$, $\ell\ge0$.
Since the numbers $j$ and $h+j$, $0\le j<h$, are exactly the numbers $0,1,\dots,m-1$, we conclude:
\begin{quote}
($\ast$) the right turn points of each of the $m$ strategies are $\rho^{\,n_0},\rho^{\,n_0+m},\rho^{\,n_0+2m},\dots$ for some $n_0\in\{0,\dots,m-1\}$, and different strategies have different values of $n_0$.
\end{quote}
In particular, for every integer $n\ge0$ exactly one of the strategies has $\rho^{\,n}$ as a right turn point, its next smaller right turn point (if there is one) is $\rho^{\,n-m}$, and the $m$ consecutive powers $\rho^{\,n},\rho^{\,n+1},\dots,\rho^{\,n+m-1}$ are right turn points of $m$ different strategies.
The same statement holds for left turn points, with the roles of $S_{\text{right},j}$ and $S_{\text{left},j}$ exchanged.

Let $t$ be a target with $|t|\ge1$ to the right of the origin (the case of a target to the left is symmetric), and let $n\ge0$ be the smallest integer with $\rho^{\,n}\ge|t|$.
For $\ell=0,1,\dots,m-1$ let $Z_\ell$ be the strategy that has $\rho^{\,n+\ell}$ as a right turn point; by ($\ast$), $Z_0,\dots,Z_{m-1}$ are all the $m$ strategies.
The right turn points of $Z_\ell$ that are smaller than $\rho^{\,n+\ell}$ are at most $\rho^{\,n+\ell-m}\le\rho^{\,n-1}<|t|$, so $Z_\ell$ finds the target in the round whose turn point is $\rho^{\,n+\ell}$.
The turn points of the earlier rounds of $Z_\ell$ are $\rho^{\,n+\ell}r^{-1},\rho^{\,n+\ell}r^{-2},\dots$, and their sum is less than $\rho^{\,n+\ell}/(r-1)$. By \eqref{eq:cost}, $\cost(Z_\ell,t)<|t|+2\rho^{\,n+\ell}/(r-1)$, and the expected cost of the algorithm is less than
\begin{align*}
|t|+\frac{2}{m\,(r-1)}\sum_{\ell=0}^{m-1}\rho^{\,n+\ell}
\;&=\;|t|+\frac{2\,\rho^{\,n}}{m\,(r-1)}\cdot\frac{\rho^{\,m}-1}{\rho-1}
\;=\;|t|+\frac{2}{m}\cdot\frac{\rho^{\,n}\,(r+1)}{\rho-1}\\
&<\;\Bigl(1+\frac{2}{m}\cdot\frac{\rho\,(\rho^{\,h}+1)}{\rho-1}\Bigr)\,|t| ,
\end{align*}
where we used $\rho^{\,m}=r^2$ and $\rho^{\,n}<\rho\,|t|$. By the choice of $\rho=\rho_k$ the last expression is $\fgeo(k)\,|t|$.
\end{proof}

\subsection{The lower bound}

\begin{theorem}\label{thm:kbit-lower}
Let $k\ge1$. Every randomized search strategy that uses $k$ unbiased random bits has competitive ratio at least $\fgeo(k)$.
\end{theorem}
\begin{proof}
The proof is the same as that of Theorem~\ref{thm:onebit-lower}. Let $\{S_1,\dots,S_m\}$ be a $k$-bit strategy that is $R$-competitive, so that for some constant $c$ we have $\sum_j\cost(S_j,t)\le mR\,|t|+mc$ whenever $|t|\ge1$.
With the notation introduced before Lemma~\ref{lem:exchange}, the argument that led to \eqref{eq:right} and \eqref{eq:left} now gives
\begin{align}
A_n+B_{n+p}&\;\le\;h\,(R-1)\,a_n+h\,c &&\text{for all $n$ with $a_n\ge1$,}\label{eq:right-k}\\
B_n+A_{n+m-p}&\;\le\;h\,(R-1)\,b_n+h\,c &&\text{for all $n$ with $b_n\ge1$.}\label{eq:left-k}
\end{align}
Define $T_n=A_n+B_{n+p-h}$ for $n>h$. Adding \eqref{eq:right-k} for the index $n$ and \eqref{eq:left-k} for the index $n+p-h$ we obtain, for all sufficiently large $n$,
\begin{align*}
T_n+T_{n+h}\;&=\;\bigl(A_n+B_{n+p}\bigr)+\bigl(B_{n+p-h}+A_{n+h}\bigr)\\
&\le\;h\,(R-1)\bigl(a_n+b_{n+p-h}\bigr)+mc\;=\;h\,(R-1)\,(T_n-T_{n-1})+mc .
\end{align*}
The sequence $(T_n)$ is again positive, non-decreasing and unbounded, so by Lemma~\ref{lem:recurrence} with $\gamma=h(R-1)$ we conclude that $h(R-1)\ge\mu_h$, i.e., $R\ge1+\mu_h/h=\fgeo(k)$.
\end{proof}

Theorems~\ref{thm:kbit-upper} and~\ref{thm:kbit-lower}, together with the classical result for $k=0$, determine the trade-off exactly.

\begin{corollary}\label{cor:exact}
For every $k\ge0$,
\[
f(k)\;=\;\fgeo(k)\;=\;1+\frac{2}{2^k}\,\min_{x>1}\frac{x\,(x^{2^{k-1}}+1)}{x-1}.
\]
\end{corollary}

\begin{remark}
The only property of the number $m=2^k$ used in the proofs of Theorems~\ref{thm:kbit-upper} and~\ref{thm:kbit-lower} is that it is even. Hence for every even $m$ the optimal competitive ratio of a randomized strategy that chooses uniformly at random among $m$ deterministic strategies is $1+\frac2m\,\mu_{m/2}$.
\end{remark}

\subsection{The trade-off}

Table~\ref{tab:values} lists the first values of $f(k)$ together with the parameters of the optimal algorithm. The ratio $r_k$ of the geometric strategies used by \kbit\ increases from the ratio $2$ of the doubling strategy towards the ratio $\rstar$ of \smartcow, and the last column of the table illustrates the following theorem.

\begin{theorem}\label{thm:asymptotics}
$f(k)=\Rstar\,\bigl(1+2^{-k}\bigr)+O(4^{-k})$. More precisely, there is a constant $C$ such that for all $k\ge1$, with $m=2^k$,
\[
\Rstar+\frac{\Rstar}{m}-\frac{C}{m^2}\;\le\;f(k)\;\le\;\Rstar+\frac{\Rstar}{m}+\frac{\Rstar\ln\rstar}{3\,m^2}.
\]
\end{theorem}
\begin{proof}
By Corollary~\ref{cor:exact} we have $f(k)=\fgeo(k)$, and substituting $x=r^{2/m}$ in \eqref{eq:fgeo} gives $f(k)=\min_{r>1}R_m(r)$, where
\[
R_m(r)\;=\;1+\frac{2\,(r+1)}{m}\cdot\frac{1}{1-r^{-2/m}}\;=\;1+\frac{2\,(r+1)}{m}\cdot\frac{1}{1-e^{-y}},\qquad y=\frac{2\ln r}{m}.
\]
For all $y>0$ we have
\begin{equation}\label{eq:expbound}
\frac1y+\frac12\;\le\;\frac{1}{1-e^{-y}}\;\le\;\frac1y+\frac12+\frac{y}{12};
\end{equation}
indeed $\frac{1}{1-e^{-y}}=\frac12+\frac1y\cdot\frac y2\coth\frac y2$, and $1\le z\coth z\le1+z^2/3$ for all $z>0$.
Multiplying \eqref{eq:expbound} by $2(r+1)/m$ we obtain, for all $r>1$,
\begin{equation}\label{eq:sandwich}
\varphi(r)+\frac{r+1}{m}\;\le\;R_m(r)\;\le\;\varphi(r)+\frac{r+1}{m}+\frac{(r+1)\ln r}{3\,m^2},\qquad\text{where }\varphi(r)=1+\frac{r+1}{\ln r}.
\end{equation}
The function $\varphi$ is the competitive ratio of \smartcow\ with ratio $r$ \cite{KRT96}. We have $\varphi'(r)=N(r)/(\ln r)^2$ with $N(r)=\ln r-1-1/r$, and $N$ is increasing with $N(\rstar)=0$ by the definition of $\rstar$. Hence $\varphi$ is decreasing on $(1,\rstar]$ and increasing on $[\rstar,\infty)$, its minimum is $\varphi(\rstar)=1+\rstar=\Rstar$ (using $\ln\rstar=(\rstar+1)/\rstar$), and $\varphi''(\rstar)=N'(\rstar)/(\ln\rstar)^2>0$.
Consequently there are constants $c_0>0$ and $\eta>0$ such that 
\begin{equation}\label{eq:quadratic}
\varphi(r)\ge\Rstar+c_0\,(r-\rstar)^2\ \text{ if }|r-\rstar|\le\eta,\qquad\text{and}\qquad\varphi(r)\ge\Rstar+c_0\,\eta^2\ \text{ if }|r-\rstar|\ge\eta .
\end{equation}
Indeed, let $c_0=\varphi''(\rstar)/4$. Since $\varphi''$ is continuous, we can choose $\eta>0$ with $\rstar-\eta>1$ such that $\varphi''(r)\ge2c_0$ whenever $|r-\rstar|\le\eta$. For such $r$, Taylor's theorem and $\varphi'(\rstar)=0$ give $\varphi(r)=\Rstar+\frac12\varphi''(\xi)(r-\rstar)^2$ for some $\xi$ between $r$ and $\rstar$, and hence $\varphi(r)\ge\Rstar+c_0(r-\rstar)^2$. In particular $\varphi(\rstar\pm\eta)\ge\Rstar+c_0\eta^2$, and since $\varphi$ is decreasing on $(1,\rstar]$ and increasing on $[\rstar,\infty)$, the same lower bound holds for all $r$ with $|r-\rstar|\ge\eta$. 

\emph{Upper bound.} By \eqref{eq:sandwich} with $r=\rstar$, and since $\rstar+1=\Rstar$, we get $f(k)\le R_m(\rstar)\le\Rstar+\Rstar/m+\Rstar\ln\rstar/(3m^2)$.

\emph{Lower bound.} Let $r>1$. If $|r-\rstar|\le\eta$, then by \eqref{eq:sandwich} and \eqref{eq:quadratic}
\[
R_m(r)\;\ge\;\Rstar+c_0\,(r-\rstar)^2+\frac{\rstar+1}{m}+\frac{r-\rstar}{m}\;\ge\;\Rstar+\frac{\Rstar}{m}-\frac{1}{4\,c_0\,m^2},
\]
because $c_0s^2+s/m\ge-1/(4c_0m^2)$ for all real $s$. If $|r-\rstar|\ge\eta$, then $R_m(r)\ge\Rstar+c_0\eta^2\ge\Rstar+\Rstar/m$ as soon as $m\ge\Rstar/(c_0\eta^2)$. This proves the lower bound for all sufficiently large $m$ with $C=1/(4c_0)$; since $f(k)\ge\Rstar$ for all $k$, it holds for all $k\ge1$ after increasing $C$ if necessary.
\end{proof}

Numerically, the quantity $4^k\bigl(f(k)-\Rstar-\Rstar2^{-k}\bigr)$ converges to approximately $-0.339$; a second-order expansion of $R_m$ around $\rstar$ suggests that the limit is $\Rstar(\frac13\ln\rstar-\frac12)$. Thus $f(k)$ is in fact slightly smaller than $\Rstar(1+2^{-k})$, and each additional random bit slightly more than halves the excess over $\Rstar$.

\begin{table}[t]\centering
\begin{tabular}{rrrrrr}
\toprule
$k$ & $m=2^k$ & $\rho_k$ & $r_k=\rho_k^{\,m/2}$ & $f(k)$ & $2^k\,(f(k)-\Rstar)$\\
\midrule
0 & 1 & 4.000000 & 2.000000 & 9.000000 & 4.4089\\
1 & 2 & 2.414214 & 2.414214 & 6.828427 & 4.4746\\
2 & 4 & 1.677651 & 2.814512 & 5.721768 & 4.5226\\
3 & 8 & 1.329917 & 3.128230 & 5.160287 & 4.5533\\
4 & 16 & 1.162482 & 3.334950 & 4.876819 & 4.5712\\
5 & 32 & 1.080586 & 3.455786 & 4.734273 & 4.5808\\
6 & 64 & 1.040124 & 3.521480 & 4.662776 & 4.5859\\
7 & 128 & 1.020019 & 3.555785 & 4.626969 & 4.5885\\
8 & 256 & 1.009999 & 3.573321 & 4.609050 & 4.5898\\
9 & 512 & 1.004997 & 3.582188 & 4.600087 & 4.5905\\
10 & 1024 & 1.002498 & 3.586646 & 4.595605 & 4.5908\\
$\infty$ & & 1 & 3.591121 & 4.591121 & 4.5911\\
\bottomrule
\end{tabular}
\caption{The optimal competitive ratio $f(k)$ with $k$ random bits, and the parameters $\rho_k$ and $r_k$ of the algorithm \kbit\ (for $k=0$, the doubling strategy). The last column converges to $\Rstar\approx4.5911$.}\label{tab:values}
\end{table}

\begin{corollary}\label{cor:bits}
For $\delta>0$ let $k(\delta)$ be the smallest number of random bits with which a competitive ratio of at most $\Rstar+\delta$ can be achieved, i.e., $k(\delta)=\min\{k:\ f(k)\le\Rstar+\delta\}$. Then, as $\delta\to0$,
\[
\log_2\frac{\Rstar}{\delta}-O(\delta)\;\le\;k(\delta)\;<\;\log_2\frac{\Rstar}{\delta}+1+O(\delta).
\]
In particular, $\log_2(\Rstar/\delta)+O(1)$ random bits are necessary and sufficient to achieve a competitive ratio of $\Rstar+\delta$.
\end{corollary}
\begin{proof}
Let $C'=\max\{C,\Rstar\ln\rstar/3\}$, so that $|f(k)-\Rstar-\Rstar/m|\le C'/m^2$ for all $k\ge1$ by Theorem~\ref{thm:asymptotics}, where $m=2^k$.

Suppose that $f(k)\le\Rstar+\delta$. Since $f(k)>\Rstar$ for every $k$ (by \eqref{eq:sandwich}), this forces $k$ to be large when $\delta$ is small; in particular we may assume that $k\ge1$ and $m\ge2C'/\Rstar$. Then $\delta\ge\Rstar/m-C'/m^2\ge\Rstar/(2m)$, i.e., $m\ge\Rstar/(2\delta)$, and therefore $m\ge\Rstar/\delta-C'/(\delta m)\ge\Rstar/\delta-2C'/\Rstar$. Hence $k(\delta)\ge\log_2(\Rstar/\delta-2C'/\Rstar)=\log_2(\Rstar/\delta)-O(\delta)$.

Conversely, suppose that $m\ge\Rstar/\delta+2C'/\Rstar$. Then $\Rstar/m\le\delta-2C'\delta/(\Rstar m)$ and $C'/m^2\le2C'\delta/(\Rstar m)$ (as $m\ge\Rstar/(2\delta)$), so that $f(k)\le\Rstar+\Rstar/m+C'/m^2\le\Rstar+\delta$. The smallest integer $k$ with $2^k\ge\Rstar/\delta+2C'/\Rstar$ is less than $\log_2(\Rstar/\delta+2C'/\Rstar)+1=\log_2(\Rstar/\delta)+1+O(\delta)$.
\end{proof}

\section{Conclusions}\label{sec:conclusions}

We have determined the optimal competitive ratio $f(k)$ for searching on a line with $k$ unbiased random bits: $f(k)=1+2^{1-k}\min_{x>1}x(x^{2^{k-1}}+1)/(x-1)=\Rstar(1+2^{-k})+O(4^{-k})$.
It interpolates between the deterministic bound $f(0)=9$ of Beck and Newman and the randomized bound $\Rstar\approx4.5911$ of Kao, Reif and Tate; a single random bit already gives $f(1)=4+2\sqrt2\approx6.8284$, each additional bit asymptotically halves the distance to $\Rstar$, and $\log_2(\Rstar/\delta)+O(1)$ bits are necessary and sufficient to come within $\delta$ of $\Rstar$.
The optimal algorithm is a discrete version of the algorithm of Kao, Reif and Tate in which the offset of a geometric search is chosen among $2^k$ equally spaced values; the optimal ratio of the geometric search depends on $k$ and increases from $2$ to $\rstar$.
We conclude with some open problems.

\begin{enumerate}[leftmargin=2em]
\item \emph{Other sources of randomness.} Determine the optimal competitive ratio as a function of the entropy (or the min-entropy) of the random source, for instance for a single biased coin, or for a searcher that may choose among $m$ deterministic strategies with arbitrary probabilities. Our lower bound uses in an essential way that the strategies are chosen uniformly. A related question concerns the \emph{expected} rather than the worst-case number of random bits: a strategy that uses a bounded expected number of random bits may randomize over infinitely many deterministic strategies, and it is not clear how close to $\Rstar$ such a strategy can get.
\item \emph{Search on $m$ rays.} Extend the trade-off to the problem of searching for a target on one of $m\ge3$ rays emanating from the origin, for which the optimal deterministic \cite{BYCR93} and randomized \cite{KRT96,KMSY} competitive ratios are known.
\item \emph{Other search problems.} Many variants of linear search have been studied in the deterministic setting, e.g., search with turn costs \cite{DFG06,BD14}, search with faulty robots \cite{CKKNO16,KW18} and search with hints \cite{Ang23}. For several of these the power of randomization is not well understood, and one may ask for the corresponding trade-offs between randomness and competitive ratio; in the model of \cite{Ang23} it would be interesting to combine a small number of advice bits with a small number of random bits. More generally, it would be interesting to find other online problems for which the optimal competitive ratio can be determined exactly as a function of the number of random bits.
\end{enumerate}

\section*{Acknowledgements}

The author acknowledges the use of Claude, an AI model developed by Anthropic, which contributed to the development of the proofs in this paper 
and to the preparation of the manuscript. The author takes full responsibility for the content of the paper.

\end{document}